\documentclass[preprint,12pt,number,sort]{elsarticle}
\usepackage[T1]{fontenc}
\usepackage[utf8]{inputenc}
\usepackage{lmodern}
\usepackage{graphicx}
\usepackage{float}
\usepackage{booktabs}
\usepackage{url}
\usepackage{hyperref}
\hypersetup{hidelinks}
\usepackage{microtype}
\usepackage{textcomp}
\usepackage{array}
\usepackage{placeins}
\journal{Nuclear Instruments and Methods in Physics Research Section B}
\begin{document}
\begin{frontmatter}
\title{Production of C\textsuperscript{6+} ions with a Supernanogan ion source at moderate RF power}
\author[a]{M. Jolly}
\author[a]{E. Lamour\corref{cor1}}
\ead{emily.lamour@insp.jussieu.fr}
\author[a]{C. Prigent}
\author[a]{S. Mac\'e}
\author[a]{M. Trassinelli}
\author[a]{S. Steydli}
\author[b]{P. Velten}
\author[b]{O. Cosson}
\author[c]{X. Donzel}
\author[c]{P. Cailliau}
\author[c,d]{L. Maunoury}
\cortext[cor1]{Corresponding author}
\address[a]{Institut des NanoSciences de Paris, Sorbonne Universit\'e, Paris, France}
\address[b]{Normandy Hadrontherapy, Caen, France}
\address[c]{Ion Beam Applications, Louvain-la-Neuve, Belgium}
\address[d]{Grand Acc\'el\'erateur National d'Ions Lourds (GANIL), Caen, France}
\begin{abstract}
Intense beams of fully stripped carbon ions are of interest for ion--atom and ion--ion collision studies as well as for carbon-ion accelerators. The direct production of C\textsuperscript{6+} ions using the 14.5 GHz Supernanogan ECR ion source SIMPA at moderate RF power was investigated using three carbon-containing precursors (C\textsubscript{2}H\textsubscript{2}, \textsuperscript{13}CH\textsubscript{4} and \textsuperscript{13}CO\textsubscript{2}), with and without support gases (O\textsubscript{2} and He). Isotopically enriched precursors enabled the unambiguous identification of \textsuperscript{13}C\textsuperscript{6+} ions. Beam currents of 2.3 $\mu$A at 106 W with \textsuperscript{13}CH\textsubscript{4} and 2.7 $\mu$A at 150 W with \textsuperscript{13}CO\textsubscript{2} + He were obtained. Short-term current variations of approximately 1\% were measured over 15 minutes. Carbon contamination, however, resulted in long recovery times when switching to other ion species.
\end{abstract}
\end{frontmatter}
\FloatBarrier
\section{Introduction}
The study of ion--matter interactions is of great interest in various fields of physics and its applications. In plasmas, ion collisions play an important role in astrophysical environments \cite{r1,r2} and inertial confinement fusion \cite{r3,r4}. In solid matter, ion irradiation can induce structural modifications or radiation damage \cite{r5,r6} and is also of considerable importance in hadrontherapy, a field in which energetic ion beams are used for cancer treatment  \cite{r8}.
At the Institut des NanoSciences de Paris (INSP), the dynamics of electronic processes, such as electron capture, ionization and excitation is studied in ion--atom collisions and, in the near future, in ion--ion collisions. These studies initially address the low-energy regime (collision energies of a few keV/u in the center-of-mass frame), with a subsequent extension to intermediate energies (MeV/u) \cite{r10}. A primary objective is to investigate how the number of electrons initially bound to the collision partners influences these processes. This requires ion beams with a wide range of charge states, from partially stripped to fully stripped ions, for elements ranging from carbon to argon. Ion--ion collision experiments are particularly challenging because of the difficulties associated with overlapping two ion beams and the small cross sections of some electronic processes of interest, which may lead to low event rates. The availability of sufficiently intense and stable ion beams is therefore essential to obtain statistically meaningful measurements within reasonable acquisition times.
To meet these experimental requirements, INSP operates the SIMPA (Source d'Ions Multichargés de Paris) facility, equipped with a 14.5 GHz Supernanogan electron cyclotron resonance (ECR) ion source developed by Pantechnik \cite{r11,r12,r29,r30}. This source routinely produces highly charged noble-gas ion beams, such as neon and argon, as well as oxygen and nitrogen ions obtained from the homonuclear diatomic gases O\textsubscript{2} and N\textsubscript{2}. A wide range of charge states can be achieved, including, for instance, fully stripped oxygen ions (O\textsuperscript{8+}), for which beam currents of approximately 1 $\mu$A have been obtained \cite{r13}.
The production of carbon ion beams, however, requires the use of carbon-containing molecular precursors, such as CH\textsubscript{4}, CO\textsubscript{2} or C\textsubscript{2}H\textsubscript{2}. Their selection, together with the optimization of the ECR source operating parameters, is therefore of particular importance for obtaining intense beams of highly charged carbon ions. Carbon ion production is also  extensively investigated in the context of hadrontherapy, providing a useful basis for comparison with the present study.
In established carbon-ion therapy facilities, ECR ion sources generally produce C\textsuperscript{4+} or C\textsuperscript{5+} beams, which are subsequently accelerated to energies of a few MeV/u and then stripped in thin carbon foils to produce fully stripped C\textsuperscript{6+} ions before further acceleration in a synchrotron \cite{r14,r15,r16,r17}. This approach is employed, with different injector configurations, at the Heidelberg Ion Beam Therapy Center (HIT) \cite{r18,r19}, the Heavy Ion Medical Machine (HIMM) facility \cite{r15,r20}, and the Gunma University Heavy Ion Medical Center (GHM) \cite{r21,r22}. Various precursor gases and source operating conditions have been investigated to optimize carbon ion production. Table 1 summarizes representative operating parameters and extracted beam currents reported for these facilities and at the Korea Atomic Energy Research Institute (KAERI) \cite{r14,r16,r23,r24}.
\begin{table}[!htbp]
\centering
\caption{Selected operating conditions and carbon ion beam currents reported for ECR ion sources developed for carbon-ion therapy facilities.}
\scriptsize
\setlength{\tabcolsep}{3pt}
\resizebox{\linewidth}{!}{%
\begin{tabular}{@{}llcccccc@{}}
\toprule
\textbf{Facility / ECRIS} & \textbf{Gas} & \textbf{Ion} & \textbf{Current ($\mu$A)} & \textbf{RF (GHz)} & \textbf{Power (W)} & \textbf{Extraction (kV)} & \textbf{Ref.} \\
\midrule
HIT / Supernanogan & CO\textsubscript{2} + He & C\textsuperscript{4+} & 200 & 14.5 & 240 & 24 & \cite{r14} \\
HIMM / LAPECR3 & CH\textsubscript{4} & C\textsuperscript{4+} & 300 & 14.5 & 270 & 24 & \cite{r24} \\
HIMM / LAPECR3 & CH\textsubscript{4} & C\textsuperscript{5+} & 100 & 14.5 & 270 & 24 & \cite{r24} \\
GHM / KeiGM & CH\textsubscript{4} & C\textsuperscript{4+} & 600 & 10 & 250 & 30 & \cite{r16} \\
KAERI / ECRIS & CO\textsubscript{2} & C\textsuperscript{4+} & $\approx$12 & 14.5 & 600 & 15 & \cite{r23} \\
KAERI / ECRIS & CH\textsubscript{4} & C\textsuperscript{4+} & $\approx$5 & 14.5 & 600 & 15 & \cite{r23} \\
KAERI / ECRIS & CO\textsubscript{2} + He & C\textsuperscript{4+} & 53 & 14.5 & 450 & 15 & \cite{r23} \\
\bottomrule
\end{tabular}
}
\vspace{3pt}\par\raggedright\footnotesize Values were obtained under different optimization conditions and are not directly comparable maxima. HIMM currents reflect beam-quality/emittance optimization. KAERI: the 53 $\mu$A result was obtained using CO\textsubscript{2}:He = 1:8 and a biased disk at -150 V; approximate pure-gas currents were estimated from published plots.
\end{table}
The direct production of fully stripped carbon ions has also been investigated using ECR ion sources. Muramatsu et al. \cite{r16} reported a C\textsuperscript{6+} beam current of 7.8 $\mu$A using the Kei2 prototype in pulsed operation, although the corresponding RF power was not specified. Smirnov et al. \cite{r25} subsequently reported a C\textsuperscript{6+} beam current capability of up to 3 $\mu$A for a Supernanogan-type source, while a similar value was reported by Talec and Bertrand \cite{r26}, without detailed RF operating conditions. These results demonstrate the feasibility of direct C\textsuperscript{6+} production and motivate further characterization of compact ECR ion sources at moderate RF power.
The direct production of C\textsuperscript{6+} ions is particularly relevant to the C400 IONS system developed by Normandy Hadrontherapy (NHa), in collaboration with Ion Beam Applications (IBA) \cite{r27,r28}. Based on an isochronous cyclotron designed to accelerate fully stripped carbon and helium ions up to 400 MeV/u, this system requires C\textsuperscript{6+} ions to be produced directly by the ion source, unlike conventional synchrotron-based facilities. The required extracted current is of the order of a few microamperes, with additional constraints on beam purity, stability and availability. A dedicated 14.5 GHz ECR ion source has been designed to address these requirements \cite{r28}.
In this context, experiments were carried out with SIMPA, in collaboration with Normandy Hadrontherapy and IBA, to investigate the direct production of C\textsuperscript{6+} ions at moderate RF power. The objective was to determine suitable operating conditions for producing intense beams of fully stripped carbon ions, both for potential applications involving dedicated carbon ion sources and for future ion--atom and ion--ion collision experiments at INSP. The present work investigates the influence of carbon-containing precursor gases and support gases on the extracted beam currents, together with the operational constraints associated with carbon ion production in a multipurpose ECR source.
\FloatBarrier
\section{Experimental setup and methodology}
\subsection{SIMPA ECR ion source and beamline}
The experiments were performed with the Supernanogan ECR ion source installed at SIMPA. A schematic representation of the source and its extraction system is shown in Fig. 1, while its main characteristics are summarized in Table 2 \cite{r11,r12,r31}. Microwave power is supplied by a klystron, with a maximum available power of 300 W. For the present measurements, the extraction voltage was set to 15 kV.
The source operates with a minimum-B magnetic configuration produced by permanent magnets providing axial confinement and a hexapole for radial confinement \cite{r32}. Electrons are heated through electron cyclotron resonance, leading to the production of highly charged ions by successive electron-impact ionizations. Microwave coupling is adjusted using a tuning plunger located on the injection side of the source. A bias electrode, positioned at the gas-injection end of the plasma chamber, is maintained at a negative potential relative to the source body to repel electrons back into the plasma, thereby reducing electron losses and improving electron confinement. The ions are extracted through the potential difference between the source body and the grounded extraction electrode.
\begin{figure}[!htbp]
\centering
\includegraphics[width=.78\linewidth,height=.78\textheight,keepaspectratio]{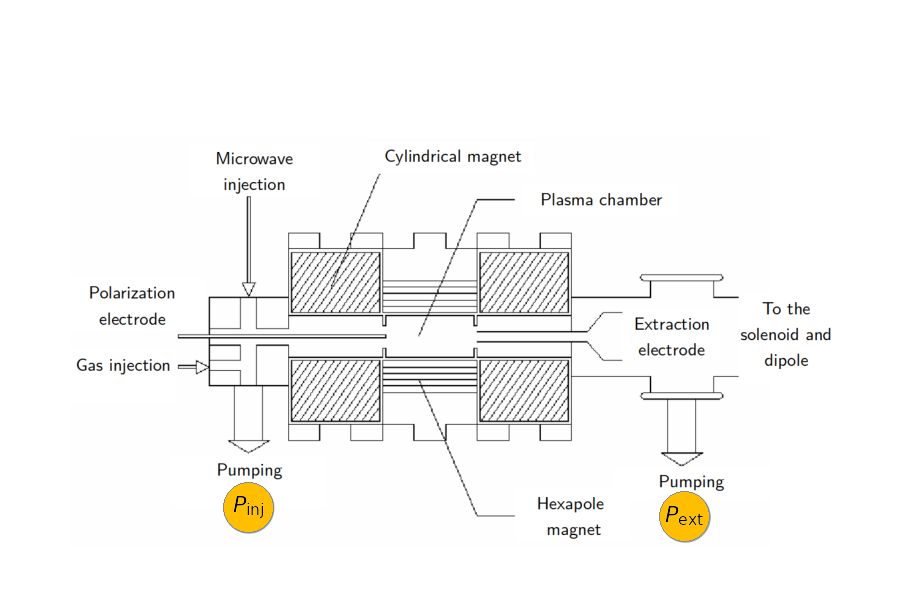}
\caption{SIMPA ECR ion source and extraction system. The locations of the pressure measurements $P_{\mathrm{inj}}$ and $P_{\mathrm{ext}}$ are indicated.}
\label{fig:1}
\end{figure}
\begin{table}[!htbp]
\centering
\caption{Main characteristics of the SIMPA ECR ion source \cite{r11,r12,r31}.}
\small
\begin{tabular}{@{}ll@{}}
\toprule
\textbf{Parameter} & \textbf{Value} \\
\midrule
RF frequency & 14.5 GHz \\
RF amplifier & Klystron \\
Maximum RF power & 300 W \\
Plasma length & 34 ± 1 mm \\
Maximum extraction voltage & 15 kV \\
Maximum B, injection & 1.18 T \\
Minimum B & 0.47 T \\
Maximum B, extraction & $\approx$ 0.97 T \\
\bottomrule
\end{tabular}
\end{table}
Thanks to turbomolecular pumping, a residual pressure of approximately 3 $\times$ 10\textsuperscript{-7} mbar is achieved in the plasma chamber in the absence of plasma. During operation, the pressure in the extraction region ($P_{\mathrm{ext}}$) is of the order of 10\textsuperscript{-6} mbar, while the pressure measured on the gas-injection side ($P_{\mathrm{inj}}$) is typically a few 10\textsuperscript{-5} mbar. A quadrupole mass spectrometer (QMS), located near the extraction system, is used to monitor residual gases, particularly nitrogen and water vapour, whose partial pressures are typically of the order of 10\textsuperscript{-8} mbar. Once the extraction voltage is fixed, the main parameters available for optimizing the plasma conditions are the injected gas composition, including the relative proportions of the carbon precursor and support gas when applicable, the injection pressure, the RF power, the bias electrode voltage and the RF tuner. Separately, the magnetic field of the beamline solenoid is adjusted to optimize the focusing and transport of the extracted ion beam.
The SIMPA source and its associated beamline are shown in Fig. 2. After extraction, the beam passes through this solenoid and is directed towards a 90$^\circ$ analyzing dipole magnet with a bending radius of 0.4 m. A Faraday cup located upstream of the dipole allows the total beam current to be monitored. At a fixed extraction voltage, the dipole selects ions according to their charge-to-mass ratio (Q/m). The selected beam current is measured using a Faraday cup located downstream of the dipole (FC1), while scanning the dipole magnetic field provides the charge-state distribution. Three quadrupole magnets and steering elements are used to optimize beam transport towards a second Faraday cup (FC2), located at the end of the beamline. Under optimized conditions, the transmission efficiency between FC1 and FC2 approaches 100\%. The beamline pressure is typically less than 10\textsuperscript{-7} mbar during operation.
\begin{figure}[!htbp]
\centering
\includegraphics[width=.92\linewidth,height=.78\textheight,keepaspectratio]{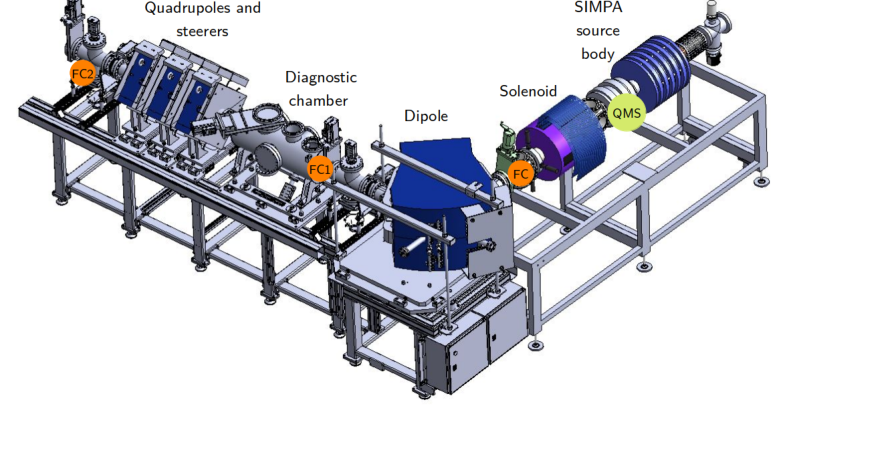}
\caption{SIMPA source and associated beamline, with analyzing magnet and beam-current diagnostics.}
\label{fig:2}
\end{figure}
\subsection{Charge-state identification and gas selection}
The identification of fully stripped carbon ions requires particular attention as the analyzing dipole selects ions according to their charge-to-mass ratio (Q/m). In particular, \textsuperscript{12}C\textsuperscript{6+} has a Q/m ratio of 1/2, identical to that of several other ion species potentially present in the extracted beam, such as \textsuperscript{16}O\textsuperscript{8+}, \textsuperscript{14}N\textsuperscript{7+} and \textsuperscript{4}He\textsuperscript{2+}. These contributions cannot be distinguished by the analyzing dipole. To overcome this limitation, isotopically enriched carbon-containing gases, \textsuperscript{13}CH\textsubscript{4} and \textsuperscript{13}CO\textsubscript{2}, were used. The Q/m ratio of \textsuperscript{13}C\textsuperscript{6+} (6/13 $\approx$ 0.462) is sufficiently different from that of the interfering species to allow its unambiguous identification with the magnetic resolution of our dipole (approximately 10 G at 660 G). Table 3 summarizes the Q/m ratios and corresponding dipole magnetic fields for the main ion species considered in this study.
\begin{table}[!htbp]
\centering
\caption{Charge-to-mass ratios and corresponding analyzing dipole magnetic fields.}
\small
\begin{tabular}{@{}lll@{}}
\toprule
\textbf{Ion species} & \textbf{Q/m} & \textbf{B (G)} \\
\midrule
O\textsuperscript{3+} & 0.19 & 1025.6 \\
\textsuperscript{13}C\textsuperscript{3+} & 0.23 & 932.2 \\
He\textsuperscript{+}, \textsuperscript{12}C\textsuperscript{3+}, O\textsuperscript{4+} & 0.25 & 894.1 \\
N\textsuperscript{4+} & 0.29 & 830.2 \\
\textsuperscript{13}C\textsuperscript{4+}, O\textsuperscript{5+} & 0.31 & 802.9 \\
\textsuperscript{12}C\textsuperscript{4+} & 0.33 & 778.2 \\
N\textsuperscript{5+} & 0.36 & 745.1 \\
\textsuperscript{13}C\textsuperscript{5+}, O\textsuperscript{6+} & 0.38 & 725.2 \\
\textsuperscript{12}C\textsuperscript{5+} & 0.42 & 689.8 \\
N\textsuperscript{6+}, O\textsuperscript{7+} & 0.43 & 681.7 \\
\textsuperscript{13}C\textsuperscript{6+} & 0.46 & 659.1 \\
\textsuperscript{4}He\textsuperscript{2+}, \textsuperscript{12}C\textsuperscript{6+}, \textsuperscript{14}N\textsuperscript{7+}, \textsuperscript{16}O\textsuperscript{8+} & 0.50 & 632.2 \\
H\textsuperscript{+} & 1.00 & 447.1 \\
\bottomrule
\end{tabular}
\vspace{3pt}\par\raggedright\footnotesize Some rows group ion species with nearby Q/m values that are not resolved by the magnetic scan.
\end{table}
Three carbon-containing precursors were investigated as the main gases: \textsuperscript{13}CH\textsubscript{4}, \textsuperscript{13}CO\textsubscript{2} and C\textsubscript{2}H\textsubscript{2}. The latter was available only with natural isotopic abundance, preventing an unambiguous identification of \textsuperscript{12}C\textsuperscript{6+} in the corresponding spectrum. Consequently, C\textsubscript{2}H\textsubscript{2} was evaluated using the C\textsuperscript{5+} charge state, whereas the isotopically enriched gases allowed direct measurements of \textsuperscript{13}C\textsuperscript{6+}.
The addition of a support gas is a well-established method for improving the production of highly charged ions in ECR sources. Gas mixing can modify the plasma conditions, including electron density, ion confinement and energy exchange between different ion species, thereby influencing the charge-state distribution. In the present study, helium was added to \textsuperscript{13}CO\textsubscript{2}, while O\textsubscript{2} was investigated as a support gas for \textsuperscript{13}CH\textsubscript{4}. The latter choice was also motivated by the routine use of oxygen in SIMPA.
The production of highly charged carbon ions involves successive electron-impact ionization processes, starting with the formation of C\textsuperscript{+} ions from the injected molecular precursors. Figure 3 shows the electron-impact cross sections for the total production of C\textsuperscript{+} from CO\textsubscript{2}, C\textsubscript{2}H\textsubscript{2} and CH\textsubscript{4} \cite{r33,r34}. The cross sections reach their maxima at electron energies of approximately 100--200 eV, with the highest values obtained for CO\textsubscript{2}, followed by C\textsubscript{2}H\textsubscript{2} and CH\textsubscript{4}. Thus, CO\textsubscript{2} appears to be a favorable precursor for the initial production of carbon ions in the plasma. The subsequent formation of higher charge states, up to fully stripped C\textsuperscript{6+}, depends on further ionization steps and on the plasma conditions established for each gas.
\begin{figure}[!htbp]
\centering
\includegraphics[width=.78\linewidth,height=.78\textheight,keepaspectratio]{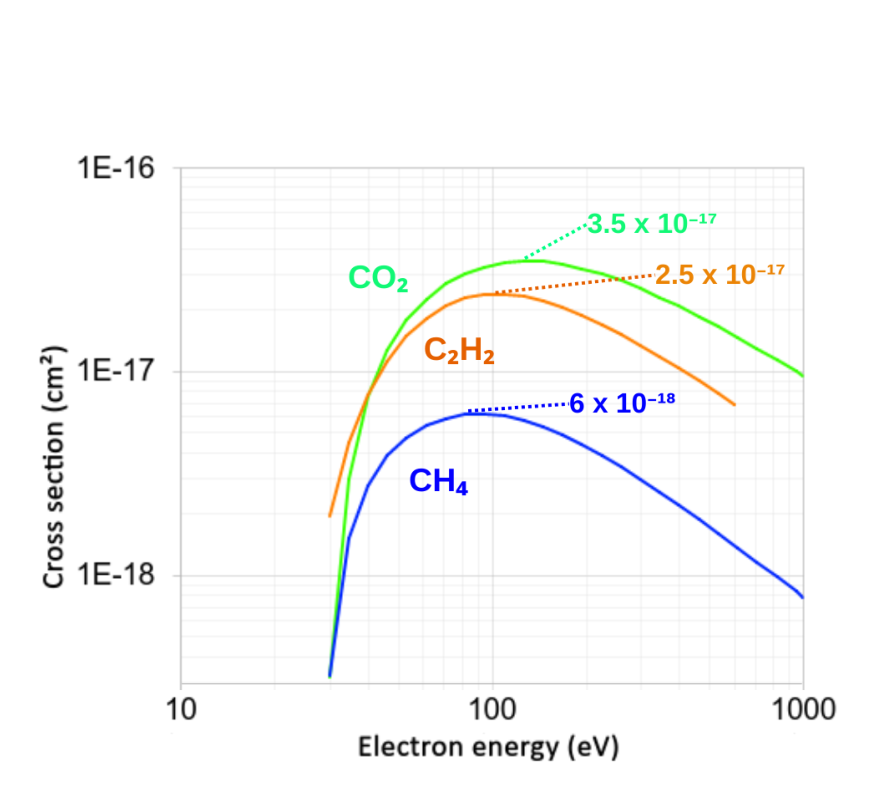}
\caption{Electron-impact cross sections for the total production of C\textsuperscript{+} from three carbon-containing precursors \cite{r33,r34}.}
\label{fig:3}
\end{figure}
\subsection{Beam optimization procedure}
The production of C\textsuperscript{5+} and C\textsuperscript{6+} ions requires the successive removal of the two K-shell electrons, with ionization energies of 392.1 and 490.0 eV, respectively, compared with only 64.5 eV for the C\textsuperscript{3+} $\rightarrow$ C\textsuperscript{4+} transition \cite{r35}. The formation of fully stripped carbon ions therefore requires a sufficient population of energetic electrons in the plasma. Moreover, carbon ions must remain confined long enough to undergo successive electron-impact ionization processes, while competing losses through charge exchange with neutral particles and diffusion towards the plasma chamber walls must be limited. Consequently, the production of C\textsuperscript{6+} ions depends on several coupled plasma parameters, including the electron energy distribution, electron density, ion confinement time and neutral gas density. These parameters are influenced by the operating conditions of the ECR source, particularly the RF power, gas pressure and magnetic confinement.\\
The optimization procedure consisted of progressively tuning the source towards higher carbon charge states. Initially, the production of C\textsuperscript{3+} ions was optimized to reach a current of approximately 20 $\mu$A, measured with the Faraday cup FC1. The analyzing dipole was then adjusted to select either \textsuperscript{13}C\textsuperscript{6+}, when using isotopically enriched precursors, or \textsuperscript{12}C\textsuperscript{5+} in the case of C\textsubscript{2}H\textsubscript{2}. The injected gas pressure, RF power and bias electrode voltage were subsequently adjusted to maximize the selected ion current. For each configuration, the magnetic field of the beamline solenoid was also optimized for the charge state of interest and then kept fixed during the dipole magnetic-field scans. Consequently, the currents measured for the other charge states in these spectra do not necessarily correspond to their individually optimized values.
\FloatBarrier
\section{Results and discussion}
The extracted beam currents were measured as a function of the analyzing dipole magnetic field for the three carbon-containing precursors investigated successively: C\textsubscript{2}H\textsubscript{2}, \textsuperscript{13}CH\textsubscript{4} and \textsuperscript{13}CO\textsubscript{2}. Figure 4 presents the corresponding charge-state distributions, obtained with the source optimized for either \textsuperscript{12}C\textsuperscript{5+} or \textsuperscript{13}C\textsuperscript{6+}, with and without support gases where applicable. Figure 5 shows enlarged views of the regions corresponding to the carbon charge states of interest. In addition to the ion species originating from the injected gases, the spectra reveal contributions from residual contaminants—notably nitrogen and oxygen—which are particularly pronounced in Figure 4(a). In this particular case, the presence of peaks corresponding to oxygen is attributed to the presence of water. The intensity of the nitrogen peaks decreases over the course of the experiments from Fig.4(a) to Fig.4(c), consistent with progressive improvement of the vacuum conditions following the opening of the source. Table 4 summarizes the maximum extracted carbon ion currents and the corresponding optimized operating parameters.
\begin{table}[!htbp]
\centering
\caption{Maximum extracted carbon ion beam currents and corresponding operating parameters for each precursor or gas mixture. The reported bias voltages are magnitudes of negative electrode potentials relative to the source body.}
\scriptsize
\setlength{\tabcolsep}{3pt}
\resizebox{\linewidth}{!}{%
\begin{tabular}{@{}llcccc@{}}
\toprule
\textbf{Gas} & \textbf{Ion} & \textbf{Current ($\mu$A)} & \textbf{RF power (W)} & \textbf{\boldmath$P_{\mathrm{inj}}$ (mbar)} & \textbf{Bias (V)} \\
\midrule
C\textsubscript{2}H\textsubscript{2} & \textsuperscript{12}C\textsuperscript{5+} & 5.4 & 100 & 5.0 $\times$ 10\textsuperscript{-5} & 174 \\
\textsuperscript{13}CH\textsubscript{4} & \textsuperscript{13}C\textsuperscript{6+} & 2.3 & 106 & 6.7 $\times$ 10\textsuperscript{-5} & 220 \\
\textsuperscript{13}CH\textsubscript{4} + O\textsubscript{2} & \textsuperscript{13}C\textsuperscript{6+} & 1.9 & 107 & --- & 220 \\
\textsuperscript{13}CO\textsubscript{2} & \textsuperscript{13}C\textsuperscript{6+} & 1.1 & 130 & 5.1 $\times$ 10\textsuperscript{-5} & 161 \\
\textsuperscript{13}CO\textsubscript{2} + He & \textsuperscript{13}C\textsuperscript{6+} & 2.7 & 150 & 5.8 $\times$ 10\textsuperscript{-5} & 137 \\
\bottomrule
\end{tabular}
}
\end{table}
\begin{figure}[!htbp]
\centering
\includegraphics[width=.92\linewidth,height=.78\textheight,keepaspectratio]{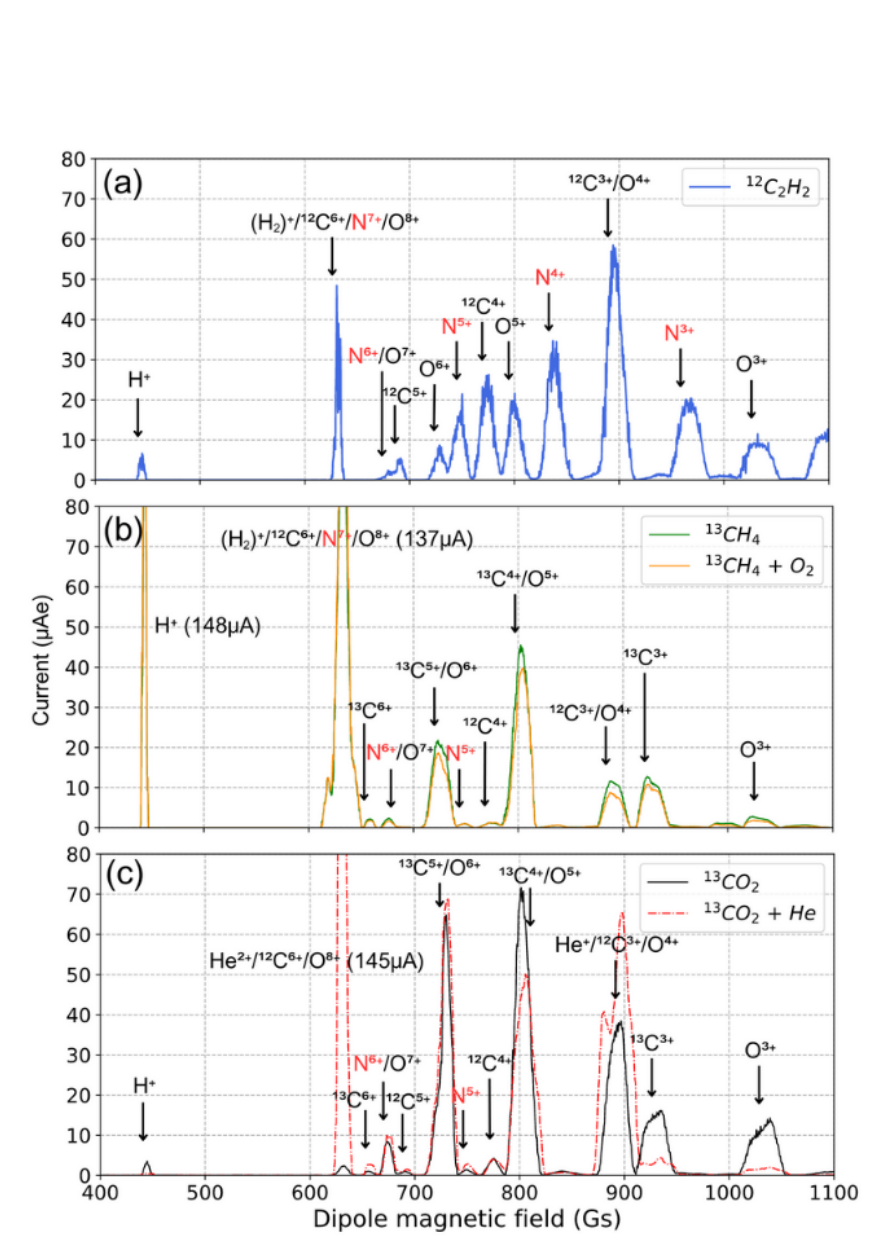}
\caption{Extracted ion currents as a function of the analyzing dipole magnetic field for (a) C\textsubscript{2}H\textsubscript{2}, (b) \textsuperscript{13}CH\textsubscript{4} and (c) \textsuperscript{13}CO\textsubscript{2}, including measurements with support gases where applicable. The ion species and charge states corresponding to the different peaks are indicated. When a peak is not fully visible, its current is reported in parentheses.}
\label{fig:4}
\end{figure}
\begin{figure}[!htbp]
\centering
\includegraphics[width=.92\linewidth,height=.78\textheight,keepaspectratio]{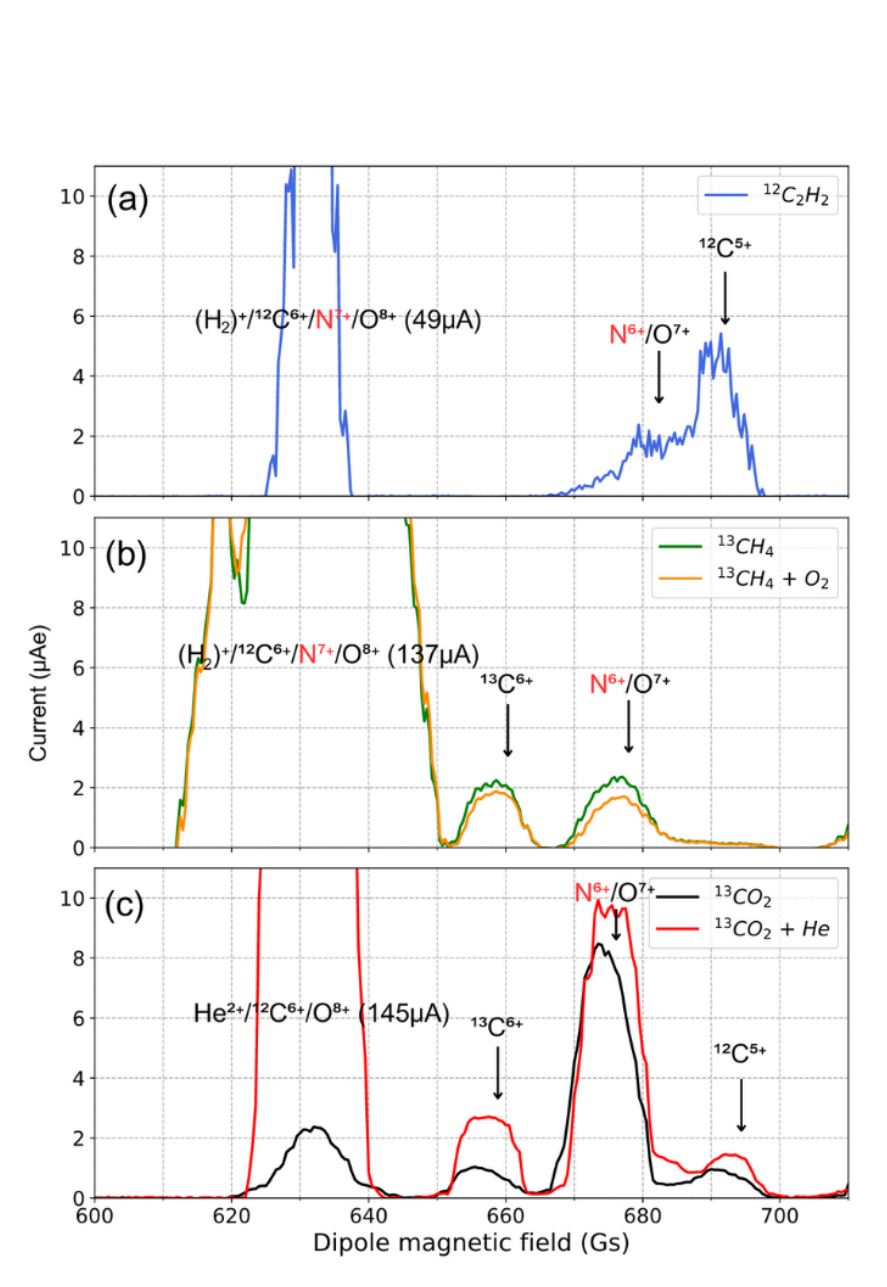}
\caption{Zooms of the Fig. 4 distributions around the \textsuperscript{12}C\textsuperscript{5+} and \textsuperscript{13}C\textsuperscript{6+} peaks.}
\label{fig:5}
\end{figure}
\subsection{Carbon precursor gases alone}
With C\textsubscript{2}H\textsubscript{2}, a maximum \textsuperscript{12}C\textsuperscript{5+} beam current of 5.4 $\mu$A was obtained at an RF power of 100 W, despite relatively intense nitrogen contamination. However, significant plasma instabilities were observed during these measurements, requiring frequent adjustments of the source operating parameters. Furthermore, as discussed in Section 2.2, the \textsuperscript{12}C\textsuperscript{6+} contribution could not be distinguished from other ion species with the same Q/m ratio. Consequently, these measurements do not allow us to draw conclusions regarding the efficiency of C\textsuperscript{6+} production using C\textsubscript{2}H\textsubscript{2}.
Previous studies by Drentje et al. \cite{Drentje2008} showed that the carbon-to-hydrogen ratio of hydrocarbon precursors influences C\textsuperscript{4+} and C\textsuperscript{5+} production, with C\textsubscript{2}H\textsubscript{2} often yielding high currents, although no unambiguous optimum was identified for C\textsuperscript{5+}. They also reported approximately 10\% higher C\textsuperscript{5+} currents with CD\textsubscript{4} and C\textsubscript{4}D\textsubscript{10} than with their hydrogenated counterparts, suggesting a possible mass-dependent contribution to gas-mixing effects.\\
For the two isotopically enriched precursors, \textsuperscript{13}C\textsuperscript{6+} beam currents of 2.3 $\mu$A and 1.1 $\mu$A were obtained using \textsuperscript{13}CH\textsubscript{4} and \textsuperscript{13}CO\textsubscript{2}, respectively, without support gas. The corresponding RF powers were 106 W and 130 W. These results demonstrate the direct production of fully stripped carbon ions with SIMPA at moderate RF power. Interestingly, although CO\textsubscript{2} exhibits a higher electron-impact cross section for the initial production of C\textsuperscript{+} ions (Fig. 3), the extracted \textsuperscript{13}C\textsuperscript{6+} current obtained with CO\textsubscript{2} alone was lower than that obtained with CH\textsubscript{4}. This illustrates the importance of the subsequent ionization steps and plasma conditions in the production of fully stripped carbon ions.
Similar trends have been reported for lower carbon charge states in other ECR ion sources. Drentje et al. \cite{Drentje2008} noted that earlier experiments favored CH\textsubscript{4} over CO\textsubscript{2} for charge states above C\textsuperscript{3+}, although their systematic study also identified other effective hydrocarbon precursors. More recently, Castro et al. \cite{Castro2023} reported also higher C\textsuperscript{4+} and C\textsuperscript{5+} currents for CH\textsubscript{4} than for  CO\textsubscript{2} with the 18 GHz AISHa source (it should be noted that, in this study, helium was used as a support gas in both cases). These observations are qualitatively consistent with the higher \textsuperscript{13}C\textsuperscript{6+} current obtained here using CH\textsubscript{4} alone rather than CO\textsubscript{2} alone. However, since the source operating parameters were independently optimized for each precursor (Table 4), and because the charge states, gas mixtures and source characteristics differ between studies, these results should not be interpreted as a quantitative comparison of the intrinsic efficiencies of the precursors.
\subsection{Influence of support gases}
The addition of O\textsubscript{2} to \textsuperscript{13}CH\textsubscript{4} did not improve the production of \textsuperscript{13}C\textsuperscript{6+} ions. The maximum extracted current decreased from 2.3 $\mu$A with \textsuperscript{13}CH\textsubscript{4} alone to 1.9 $\mu$A with the gas mixture, at nearly identical RF powers of 106 and 107 W, respectively. Moreover, plasma instabilities were observed when O\textsubscript{2} was introduced. Under the conditions investigated, oxygen addition therefore provided no benefit for the production of fully stripped carbon ions.
In contrast, the addition of helium to \textsuperscript{13}CO\textsubscript{2} led to a significant improvement in the extracted \textsuperscript{13}C\textsuperscript{6+} current, which increased from 1.1 to 2.7 $\mu$A, corresponding to an enhancement by a factor of approximately 2.5. The highest current was obtained at an RF power of only 150 W. As the RF power, injection pressure and bias voltage were independently optimized for each gas configuration (Table 4), this improvement reflects the combined effects of helium addition and source optimization, rather than the isolated influence of gas mixing.
For \textsuperscript{13}CO\textsubscript{2}, the magnitude of the bias electrode voltage decreased from 161 to 137 V upon helium addition, while the other source parameters were also reoptimized (Table 4). Lee et al. \cite{r23} similarly reported improved C\textsuperscript{4+} production using CO\textsubscript{2} + He in combination with biased-disk and magnetic-field optimization, highlighting the importance of considering these operating parameters together.
The contrasting responses to He and O\textsubscript{2} addition can be discussed in the context of gas-mixing effects in ECR plasmas, although different carbon precursors were used for the two mixtures. Drentje et al. \cite{Drentje2008} discussed ion cooling by lighter species, through collisional energy transfer or reduced turbulent heating, as a possible mechanism for improved ion confinement. Muramatsu et al. \cite{Muramatsu2008} pointed out that oxygen, being heavier than carbon, is not a favorable mixing species for the production of highly charged carbon ions. Castro et al. \cite{Castro2023} also invoked more favorable carbon-ion confinement to interpret the higher C\textsuperscript{4+} and C\textsuperscript{5+} currents obtained with CH\textsubscript{4} + He than with CO\textsubscript{2} + He. Our results are qualitatively consistent with these interpretations, although the relevant plasma parameters, particularly ion temperature and confinement time, were not measured and the underlying mechanisms cannot be established from the present data.
Nevertheless, the resulting current is particularly encouraging for future ion--atom and ion--ion collision experiments, where sufficiently intense ion beams are essential to compensate for potentially low event rates.
\subsection{Operational considerations}
The addition of helium to \textsuperscript{13}CO\textsubscript{2} also leads to a significant increase in the peak at Q/m = 1/2, particularly due to the production of \textsuperscript{4}He\textsuperscript{2+} ions. Although this does not affect the identification of \textsuperscript{13}C\textsuperscript{6+}, it represents a limitation for applications requiring a pure \textsuperscript{12}C\textsuperscript{6+} beam, since both \textsuperscript{12}C\textsuperscript{6+} and \textsuperscript{4}He\textsuperscript{2+} have the same Q/m ratio. Replacing \textsuperscript{4}He with \textsuperscript{3}He could eliminate this particular overlap, but would not resolve possible contributions from other species, such as \textsuperscript{16}O\textsuperscript{8+} and \textsuperscript{14}N\textsuperscript{7+}.
A short-term beam-current stability measurement showed variations of approximately 1\% over 15 minutes. This result is encouraging, although longer measurements would be necessary to assess the stability over several hours.\\
Another important operational limitation concerns carbon contamination of the ion source. Following the carbon production experiments, several weeks of operation were required to recover the usual source conditions for other ion species, particularly oxygen and argon. Such recovery times represent a significant constraint for a multipurpose ion source like SIMPA, where frequent changes between different ion species are required. This limitation would be less critical for a source dedicated to carbon ion production.
Beyond the maximum extracted beam current, long-term stability, reliability and operational flexibility are important criteria when selecting carbon precursors and support gases. As emphasized by Tinschert et al. \cite{r14} for ECR ion sources used in carbon-ion therapy, these operational considerations are essential for sustained beam production.
\FloatBarrier
\section{Conclusion}
The present work demonstrates the direct production of fully stripped carbon ions with the 14.5 GHz Supernanogan ECR ion source SIMPA at moderate RF power. The use of isotopically enriched carbon precursors enabled the unambiguous identification of \textsuperscript{13}C\textsuperscript{6+} ions, with a beam current of 2.3 $\mu$A obtained using \textsuperscript{13}CH\textsubscript{4} alone at only 106 W, while the highest current of 2.7 $\mu$A was achieved with \textsuperscript{13}CO\textsubscript{2} + He at 150 W. The different responses to support gas addition, with a significant improvement for \textsuperscript{13}CO\textsubscript{2} + He but no benefit for \textsuperscript{13}CH\textsubscript{4} + O\textsubscript{2}, highlight the importance of optimizing the operating conditions for each gas configuration. These results extend to fully stripped carbon ions some of the qualitative trends previously observed for C\textsuperscript{4+} and C\textsuperscript{5+} concerning precursor choice and gas mixing, although the underlying plasma mechanisms remain to be established for C\textsuperscript{6+}.
Beyond the extracted beam currents, a short-term current variation of approximately 1\% was measured over 15 minutes. However, carbon operation also resulted in persistent contamination of the ion source, requiring several weeks to recover the usual operating conditions for other ion species. This represents a significant limitation for a multipurpose source such as SIMPA, although it would be less critical for a source dedicated only to carbon ion production.
These results provide useful experimental information for the development of dedicated carbon ion sources and are particularly encouraging for future ion--atom and ion--ion collision studies, where sufficiently intense and stable ion beams are essential to investigate electronic processes with potentially low event rates.
\section*{Acknowledgments}
Part of the equipment is financed by the PLAS@PAR Research Federation. We kindly acknowledge funding by ANR under Project No. ANR-13-IS04-0007.
\section*{Data availability statement}
The data that support the findings of this study are available from the corresponding author upon reasonable request.
\FloatBarrier
\section*{Declaration of generative AI and AI-assisted technologies in the manuscript preparation process}
During the preparation of this manuscript, the authors used OpenAI ChatGPT to assist with language revision and clarity. All suggested modifications were reviewed and edited by the authors, who take full responsibility for the scientific content of the article.


{\small
\begin{thebibliography}{99}
\bibitem{r1} A. Bret, Collisional behaviors of astrophysical collisionless plasmas, Journal of Plasma Physics 81 (2) (2015) 455810202. 
\bibitem{r2}  M. Larsson, W. Geppert, G. Nyman, Ion chemistry in space, Reports on Progress in Physics 75 (6) (2012) 066901. 
\bibitem{r3} B. Peigney, O. Larroche, V. Tikhonchuk, Ion kinetic effects on the ignition and burn of inertial confinement fusion targets: A multi-scale approach, Physics of Plasmas 21 (12) (2014).
\bibitem{r4} R. Berger, W. Arrighi, T. Chapman, A. Dimits, J. Banks, S. Brunner, The competing effects of wave amplitude and collisions on multi-ion species suppression of stimulated brillouin scattering in inertial confinement fusion hohlraums, Physics of Plasmas 30 (4) (2023).
\bibitem{r5} A. H. Mir, et al., Using external ion irradiations for simulating self-irradiation damage in nuclear waste glasses: State of the art, recommendations and, prospects, Journal of Nuclear Materials 539 (2020) 152246.
\bibitem{r6} Y. N. Osetsky, A. F. Calder, R. E. Stoller, How do energetic ions damage metallic surfaces?, Current Opinion in Solid State and Materials Science 19 (5) (2015) 277--286.
\bibitem{r8} W. Tinganelli, M. Durante, Carbon ion radiobiology, Cancers 12 (10) (2020). doi:10.3390/cancers12103022. URL \url{https://www.mdpi.com/2072-6694/12/10/3022}
\bibitem{r10} F. Aumayr, K. Ueda, E. Sokell, S. Schippers, H. Sadeghpour, et al., Roadmap on photonic, electronic and atomic collision physics: III. Heavy particles: with zero to relativistic speeds, Journal of Physics B: Atomic, Molecular and Optical Physics 52 (17) (2019) 171003. doi:10.1088/1361-6455/ab26ea.
\bibitem{r11} A. Gumberidze, M. Trassinelli, N. Adrouche, C. Szabo, P. Indelicato, F. Haranger, J.-M. Isac, E. Lamour, E.-O. Le Bigot, J. Merot, et al., Electronic temperatures, densities, and plasma x-ray emission of a 14.5 ghz electron-cyclotron resonance ion source, Review of Scientific Instruments 81 (3) (2010) 033303.
\bibitem{r12} N. Adrouche, Diagnostic du plasma de la source d'ions ECR SIMPA par spectroscopie X, Collision d'ions néon hydrogenoïdes avec des agrégats d'argon, Theses, Université Pierre et Marie Curie - Paris VI (Sep. 2006). URL \url{https://theses.hal.science/tel-00105774}
\bibitem{r29} C. Bieth, J. L. Bouly, J. C. Curdy, S. Kantas, P. Sortais, P. Sole, J. L. Vieux-Rochaz, Electron cyclotron resonance ion source for high currents of mono- and multicharged ion and general purpose unlimited lifetime application on implantation devices, Review of Scientific Instruments 71 (2) (2000) 899-- 901. arXiv:\url{https://doi.org/10.1063/1.1150326}, doi:10.1063/1.1150326. URL \url{https://doi.org/10.1063/1.1150326}
\bibitem{r30} \url{https://www.pantechnik.com/}, accessed: 2023-04-28.
\bibitem{r13} M. Jolly, Study of many-body dynamics in ion-ion/atom collisions: a joint experimental and theoretical investigation, Ph.D. thesis, Sorbonne Université (2024).
\bibitem{r14} K. Tinschert, R. Iannucci, R. Lang, Electron cyclotron resonance ion sources in use for heavy ion cancer therapy, Review of scientific instruments 79 (2) (2008) 02C505.
\bibitem{r15} W. Chai, J. Yang, J. Xia, Y. Yuan, J. Shi, D. Yin, P. Li, G. Shen, G. Qu, X. Gao, Stripping accumulation and optimization of himm synchrotron, Nuclear Instruments and Methods in Physics Research Section A: Accelerators, Spectrometers, Detectors and Associated Equipment 763 (2014) 272--277.
\bibitem{r16} M. Muramatsu, A. Kitagawa, A. Drentje, S. Hojo, T. Ueda, H. Miyazaki, K. Yusa, M. Tashiro, K. Torikai, M. Sakama, et al., The compact electron cyclotron resonance ion source keigm for the carbon ion therapy facility at gunma university, Review of Scientific Instruments 81 (2) (2010) 02A327.
\bibitem{r17} X.-C. Xie, M.-T. Song, X.-H. Zhang, Simulation of stripping injection into hitfil with carbon ion, Chinese Physics C 37 (9) (2013) 097004.
\bibitem{r18} C. Schoemers, E. Feldmeier, J. Naumann, R. Panse, A. Peters, T. Haberer, The intensity feedback system at heidelberg ion-beam therapy centre, Nuclear Instruments and Methods in Physics Research Section A: Accelerators, Spectrometers, Detectors and Associated Equipment 795 (2015) 92--99.
\bibitem{r19} E. C. García, E. Feldmeier, M. Galonska, C. Schömers, M. Hun, S. Brons, R. Cee, S. Scheloske, A. Peters, T. Haberer, Optimization of the spill quality for the hadron therapy at the heidelberg ion-beam therapy centre, Nuclear Instruments and Methods in Physics Research Section A: Accelerators, Spectrometers, Detectors and Associated Equipment 1040 (2022) 167137.
\bibitem{r20} J. Shi, J. Yang, J. Xia, R. Mao, L. Zhou, Heavy ion medical machine (himm) slow extraction commissioning, Nuclear Instruments and Methods in Physics Research Section A: Accelerators, Spectrometers, Detectors and Associated Equipment 918 (2019) 76--81.
\bibitem{r21} T. Ohno, T. Kanai, S. Yamada, K. Yusa, M. Tashiro, H. Shimada, K. Torikai, Y. Yoshida, Y. Kitada, H. Katoh, et al., Carbon ion radiotherapy at the gunma university heavy ion medical center: new facility set-up, Cancers 3 (4) (2011) 4046--4060.
\bibitem{r22} H. Souda, S. Yamada, T. Kanai, E. Takeshita, M. Muramatsu, A. Kitagawa, M. Kanazawa, H. Izumiya, Y. Kano, Operation status of the electron cyclotron resonance ion source at gunma university, Review of Scientific Instruments 85 (2) (2014).
\bibitem{r23} C. H. Lee, B.-H. Oh, D.-S. Chang, S.-C. Jeong, Carbon beam extraction with 14.5 ghz electron cyclotron resonance ion source at korea atomic energy research institute, Review of Scientific Instruments 85 (2) (2014) 02A903.
\bibitem{r24} J. Li, Y. Cao, L. Sun, X. Zhang, J. Guo, X. Fang, H. Wang, H. Zhao, Intense carbon beams production with an all permanent magnet electron cyclotron resonance ion source for heavy ion medical machine, Review of Scientific Instruments 91 (1) (2020) 013307.
\bibitem{r25} V. L. Smirnov et al., Superconducting 70 AMeV cyclotron-injector for a hadron therapy complex, Nucl. Instrum. Methods Phys. Res. A 934 (2019) 1--9. doi:10.1016/j.nima.2019.03.099.
\bibitem{r26} L. Talec, V. Bertrand, Design of a He2+ ion source for a PET Cyclotron, 42nd European Cyclotron Progress Meeting, P-12 (2024) 51. \url{https://www.jyu.fi/en/file-download/download/public/25696}.
\bibitem{r27} J. Mandrillon, M. Abs, P. Cailliau, S. Deprez, X. Donzel, G. Goose, Y. Jongen, W. Kleeven, L. Koffel, V. Nuttens, et al., Status on nha c400 cyclotron for hadrontherapy, JACoW (2022) 264--268.
\bibitem{r28} L. Maunoury et al., Ion source developments to supply mono \& multi charged ion beams to the new NHa C400 hadrontherapy system, J. Phys.: Conf. Ser. 2743 (2024) 012090. doi:10.1088/1742-6596/2743/1/012090.
\bibitem{r31} C. Szabo, D. Attia, A. Gumberidze, P. Indelicato, E. Le Bigot, S. Schlesser, E. Lamour, J. Merot, C. Prigent, J.-P. Rozet, et al., Experiments with highly charged ions at the paris ecr ion source, simpa, in: ECRIS 2008, 18th International Workshop on ECR Ion Sources, 2008.
\bibitem{r32} R. Geller, Electron cyclotron resonance ion sources and ECR plasmas, Routledge, 2018.
\bibitem{r33} NIFS, Nifs database, \url{https://dbshino.nifs.ac.jp/nifsdb/amol/top}, accessed: 2024-05-29.
\bibitem{r34} K. Li, S. Peng, T. Ma, Y. Jiang, B. Cui, W. Wu, A. Zhang, Z. Guo, J. Chen, New progress of a 2.45 ghz ecr ion source for carbon positive ion mass spectrometry, Vacuum 219 (2024) 112670.
\bibitem{r35} NIST, Nist atomic spectra database ionization energies data for carbon, \url{https://dx.doi.org/10.18434/T4W30F}, accessed: 2024-05-29.
\bibitem{Drentje2008} A. G. Drentje, A. Kitagawa, M. Muramatsu, Experiments with fundamental aspects performed in a small ECR ion source for a new carbon therapy facility, IEEE Transactions on Plasma Science 36 (4) (2008) 1502--1511. doi:10.1109/TPS.2008.917521.
\bibitem{Castro2023} G. Castro, O. Leonardi, F. Chines, G. Costanzo, G. D\textquotesingle Agostino, A. Massara, C. Maugeri, S. Passarello, F. Russo, D. Siliato, G. Calabrese, S. Gammino, L. Celona, Experimental characterization of gaseous ion beams produced with the advanced ion source for hadrontherapy (AISHa) at 18 GHz, Review of Scientific Instruments 94 (2023) 073302. doi:10.1063/5.0146813.
\bibitem{Muramatsu2008} M. Muramatsu, A. Kitagawa, Y. Iwata, S. Hojo, Y. Sakamoto, S. Sato, H. Ogawa, S. Yamada, H. Ogawa, Y. Yoshida, T. Ueda, H. Miyazaki, A. G. Drentje, Development of compact electron cyclotron resonance ion source with permanent magnets for high-energy carbon-ion therapy, AIP Conference Proceedings 1066 (2008) 509--516. doi:10.1063/1.3033674.
\end{thebibliography}
}
\end{document}